\documentclass[11pt]{article}
\usepackage{parskip}

\usepackage[T1]{fontenc}
\usepackage{lmodern,amsmath,amssymb,amsthm,mathtools,bbm,microtype}
\usepackage[margin=1in,marginparwidth=0.85in]{geometry}
\usepackage[dvipsnames]{xcolor}
\usepackage[numbers,sort]{natbib}
\usepackage{enumitem}
\usepackage{algorithm}
\usepackage[noend]{algpseudocode}
\usepackage[textsize=scriptsize]{todonotes}
\usepackage[
    colorlinks=true,
    linkcolor=blue!70!black,
    citecolor=blue!70!black,
    urlcolor=black,
    breaklinks=true
]{hyperref}
\usepackage[capitalize,nameinlink]{cleveref}
\usepackage{etoolbox}
\mathtoolsset{showonlyrefs}  %
\makeatletter  %
\renewcommand*\MT@newlabel[1]{\global\@namedef{MT_r_#1}{}\global\@namedef{MT_r_{#1}}{}}
\makeatother
\usepackage{thmtools} %
\makeatletter
\def\theHALG@line{\thealgorithm.\arabic{ALG@line}}  %
\makeatother

\newtheorem{theorem}{Theorem}
\newtheorem{lemma}{Lemma}[section]
\newtheorem{proposition}[lemma]{Proposition}
\newtheorem{corollary}[lemma]{Corollary}

\theoremstyle{definition}
\newtheorem{definition}[lemma]{Definition}

\theoremstyle{remark}

\theoremstyle{plain}

\crefname{assumption}{Assumption}{Assumptions}
\crefname{algorithm}{Algorithm}{Algorithms}
\crefname{definition}{Definition}{Definitions}
\crefname{proposition}{Proposition}{Propositions}
\crefname{appendix}{Appendix}{Appendices}
\crefname{figure}{Figure}{Figures}

\newlist{steps}{enumerate}{1}
\setlist[steps]{label=\footnotesize\arabic*.,ref=\arabic*,leftmargin=1.9em,labelsep=.55em,topsep=3pt,itemsep=1.5pt,parsep=0pt}

\let\algpRequire\Require
\renewcommand{\Require}[1]{\noindent\textbf{Input}\enspace #1\par}
\AtBeginEnvironment{algorithmic}{\let\Require\algpRequire}

\providecommand{\mathcolor}[2]{{\color{#1}#2}}
\newcommand{\gedit}[1]{\ifmmode\expandafter\geditmath\else\expandafter\gedittext\fi{#1}}
\newcommand{\geditmath}[1]{\mathcolor{blue}{#1}}  %
\newcommand{\gedittext}[1]{{\color{blue}#1}}

\newcommand{\E}{\mathbb{E}}

\newcommand{\norm}[2][1]{\left\lVert#2\right\rVert_{#1}}   %

\newcommand{\indicator}{\mathbbm{1}}
\newcommand{\iter}[1]{^{(#1)}}
\makeatletter
\DeclareRobustCommand{\ind}{\@ifnextchar\bgroup{\iter}{\indicator}}  %
\makeatother

\newcommand{\eps}{\varepsilon}
\newcommand{\D}{\mathcal{D}}

\newcommand{\poly}{\operatorname{poly}}

\newcommand{\R}{\mathbb R}

\newcommand{\deq}{\coloneqq}
\newcommand{\X}{[0,1]^d}            %
\IfFileExists{upgreek.sty}{\usepackage[Euler]{upgreek}}{\providecommand{\updelta}{\delta}}
\newcommand{\dirac}{\updelta}       %

\newcommand{\Ftil}{\widetilde F}
\newcommand{\Ptil}{\widetilde P}
\newcommand{\Itil}{\widetilde I}
\newcommand{\Xtil}{\widetilde X}
\newcommand{\xtil}{\tilde x}
\newcommand{\cQ}{\mathcal Q}
\DeclarePairedDelimiter{\brk}{[}{]}   %
\DeclareMathOperator{\clip}{clip}
\DeclareMathOperator{\supp}{supp}
\DeclareMathOperator{\sgn}{sgn}
\DeclareMathOperator{\width}{width}

\AtBeginDocument{%
}

\hypersetup{urlcolor=blue!70!black}
\title{Computing Fixed Points of $\ell_1$-Contractions in Polynomial Time}

\author{
    Fan Chen\\
    MIT\\
    \texttt{fanchen@mit.edu}\\
    \and
    Constantinos Daskalakis\\
    MIT\\
    \texttt{costis@csail.mit.edu}
}
\date{}
\begin{document}
\maketitle
\begin{abstract}
We give a deterministic polynomial-time algorithm for computing approximate fixed points of $\ell_1$-non-expansive maps on $[0,1]^d$. In a \href{https://github.com/fan-c/Computing-Fixed-Points-of-ell_p-Contractions-in-Polynomial-Time}{companion draft}, we also give a deterministic polynomial-time algorithm for computing approximate fixed points of $\ell_p$-non-expansive maps on $[0,1]^d$, for any fixed $1<p<\infty$.
\end{abstract}

\section{Introduction}\label{sec:intro}

While computing a fixed point of a general Lipschitz function on $\X$ is known to be PPAD-hard~\citep{Pap94,etessami2010complexity}, the complexity of computing fixed points of contractive maps has long been an open question. We have known since the nineties that there exist polynomial-time algorithms for $\ell_2$-contractions~\citep{sikorski1993ellipsoid,huang1999approximating}. However, for $\ell_p$-contractions with $p \neq 2$, we have been lacking polynomial-time algorithms. The problem lies in Unique End of Potential Line~\citep{fearnley2020unique}, which lies inside CLS~\citep{daskalakis2011continuous}, but not only had we been lacking polynomial-time algorithms but even polynomial query upper bounds. Meanwhile, for contractions under general (input-provided) metrics we have known that the problem is CLS-complete~\citep{daskalakis2018converse}.

Recent breakthroughs~\citep{CLY24,HLSW25}
give algorithms with polynomial query complexity for computing fixed points of $\ell_p$-contractions on $\X$, in sharp contrast to PPAD-hard and CLS-hard problems, for which exponential query lower bounds are known~\citep{HPV89,HY20}. More recently, \citet*{DFZ26} and \citet{OpenAI26} (see also~\citep{soleymani2026quasipolynomial,Fea26}) gave polynomial-time algorithms for computing fixed points of $\ell_p$-contractions for all even $p$ and for $p=\infty$, respectively. Moreover, \citet{FK26} gave a polynomial-time algorithm for the ARRIVAL problem, which is known to reduce to $\ell_1$-contraction~\citep{Has25}. These advances give hope for a general polynomial-time algorithm for all $\ell_p$-contractions. In this work, we give a polynomial-time algorithm for the case $p=1$, taking one more step towards this general goal. Our main theorem is the following.

\begin{theorem}\label{thm:main}
Let $F:\X\to\X$ be $\ell_1$-non-expansive. For $0<\varepsilon\le 1$, there is a deterministic algorithm that returns a point $x\in\X$ satisfying $\norm{F(x)-x}\le\varepsilon$. It evaluates $F$ at $\poly(d,\log(1/\varepsilon))$ points, solves $\poly(d,\log(1/\varepsilon))$ linear programs with $\poly(d)$ variables and constraints, and performs $\poly(d,\log(1/\varepsilon))$ other arithmetic operations.
\end{theorem}

We analyze the algorithm in a real-arithmetic model of computation. We charge unit cost for each scalar arithmetic operation, each evaluation of elementary functions, and each oracle call to evaluate $F$ at some point. We bound the number of evaluations of $F$, the number of LPs solved, the number of variables and constraints in each LP, and the number of arithmetic operations performed outside the LP solver. We assume that each LP solve returns an exact optimal solution.

\paragraph{AI Usage.} GPT Astra 6.2 developed a quasi-polynomial-time algorithm for $\ell_1$-contractions in interactions with the authors. We then guided it to simplify the approach and ultimately to identify a polynomial-time algorithm on December 7, 2026. We independently verified the proof, extracted the key ideas, simplified the algorithm and analysis, and prepared the manuscript.

We have also been working on a polynomial-time algorithm for $\ell_p$-contractions with $1<p<\infty$, found through similar interactions with GPT Astra 6.2. In view of the concurrent work of \citet{KF26}, we share our draft in a \href{https://github.com/fan-c/Computing-Fixed-Points-of-ell_p-Contractions-in-Polynomial-Time}{GitHub repository}. The draft presents our understanding of the algorithm and of its connections to existing algorithmic ideas, in a more accessible form than the AI-generated arguments.

\section{Overview}\label{sec:prelim}

A map $F:\X\to\X$ is $L$-Lipschitz in $\ell_p$ if
\begin{equation}
  \norm[p]{F(x)-F(y)}\le L\,\norm[p]{x-y}\,,\qquad\forall x,y\in\X\,,
\end{equation}
where $\norm[p]{v}\deq\bigl(\sum_{j=1}^d\lvert v[j]\rvert^p\bigr)^{1/p}$ (and $\norm[\infty]{v}\deq\max_j\lvert v[j]\rvert$) is the $\ell_p$ norm. We say that $F$ is $\ell_p$-non-expansive (or non-expansive in $\ell_p$) if $F$ is $1$-Lipschitz in $\ell_p$, and that $F$ is an $\ell_p$-contraction (or contractive in $\ell_p$) if $F$ is $L$-Lipschitz in $\ell_p$ for some $L<1$. In the rest of this paper, all Lipschitz, non-expansive and contractive maps are with respect to the $\ell_1$ norm, and we write non-expansive for $\ell_1$-non-expansive.

\paragraph{Notation.}
We write $[d]\deq\{1,\ldots,d\}$ 
and $e_1,\ldots,e_d$ for the standard basis vectors in $\R^d$. For a vector $v\in\R^d$, $v[j]$ denotes its $j$-th coordinate. For a finite set $S$, $\Delta(S)$ denotes the set of distributions over $S$, and $\dirac_x$ denotes the point mass at $x$. For a finitely supported distribution $P$, we denote its support by $\supp P$. We define $\clip:\R^d\to\X$ by $(\clip x)[j]\deq\min\{1,\max\{0,x[j]\}\}$. For simplicity of presentation, we extend \emph{every} map $F:\X\to\X$ to a map from $\R^d$ to $\X\subseteq \R^d$ by setting $F(x)\deq F(\clip x)$ for $x\not\in \X$. Since $\clip$ is non-expansive, the extension of an $L$-Lipschitz map is $L$-Lipschitz.

\subsection{Central primitive: concentrated expected fixed points}

A central concept in our approach is that of a concentrated expected fixed point, which is a special case of an expected fixed point introduced by~\citet{zhang2024efficient}.

\begin{definition} \label{def:expected fixed points}
    For a map $G:\R^d\to\R^d$ and a finitely supported distribution $P$ over $\R^d$, we say that $P$ is an {\em expected $\eps$-fixed point of $G$} if
\begin{equation}
  \norm{\E_{X\sim P}[G(X)-X]}\leq \eps\,,
\end{equation}
and we say $P$ is an expected fixed point of $G$ if it is an expected $0$-fixed point. 
\end{definition}

\citet{ZhangetalExpectedfixedpoints} showed that expected fixed points can be computed efficiently. We are interested in a stronger notion: expected fixed points whose support is concentrated. To define them, we first define the \emph{width} of a finitely supported distribution $P$ as
\begin{equation}
  \width(P)\deq \sum_{j=1}^d \left(\max_{x\in\supp P}x[j]-\min_{x\in\supp P}x[j]\right)\,.
\end{equation}
Equivalently, let $I^P$ be the smallest box that contains $\supp P$,
\begin{equation}\label{eq:box}
  I^P[j]\deq\Bigl[\min_{x\in\supp P}x[j],\ \max_{x\in\supp P}x[j]\Bigr]\,,\qquad I^P\deq \prod_{j=1}^d I^P[j]\,.
\end{equation}
Then $\width(P)=\sum_{j=1}^d \lvert I^P[j]\rvert$, where $\lvert I^P[j]\rvert$ is the length of $I^P[j]$. We write $I$ for $I^P$ when $P$ is clear from context.

We call a distribution concentrated if its average width per dimension is $O(1/d)$, namely:
\begin{definition}[Concentrated Expected Fixed Point] \label{def:concentrated expected fixed points}
For $W>0$, a distribution $P$ is {\em $W$-concentrated} if $\width(P)\le W$. A {\em $W$-concentrated expected $\eps$-fixed point} of a map $G:\R^d\to\R^d$ is a $W$-concentrated finitely supported distribution $P$ that is an expected $\eps$-fixed point of $G$.
\end{definition}
In particular, for a $W$-concentrated distribution $P$, the support of $P$ lies in a box $I$, whose side lengths $\lvert I[j]\rvert$ are at most $W/d$ on average. In Section~\ref{sec:unweighted}, we describe how to compute a concentrated expected fixed point efficiently (\cref{alg:homotopy}).

\subsection{Locating the fixed point by exponential weights}\label{sec:ew-overview}

When the target width $W$ is as small as $\eps$, computing a $W$-concentrated expected $\eps$-fixed point is as hard as computing an approximate fixed point. Unfortunately, the complexity of our \cref{alg:homotopy} for computing concentrated expected fixed points scales polynomially with $1/W$; see \cref{thm:inner}. So it is not an option for us to set $W$ as small as $\eps$. What we will leverage is that, even for larger values of the width $W$, we get something useful from a concentrated expected fixed point. Indeed, suppose that $F$ is a $(1-\gamma)$-Lipschitz map  with fixed point $x^\star$. \cref{lem:box} below shows that the box $I^P$ of an expected $\eps$-fixed point $P$ of $F$ must contain $x^\star$ in \emph{at least one} coordinate, unless $\supp P$ already contains an approximate fixed point. 

\begin{lemma}\label{lem:box}
Suppose that $F:\X\to\X$ is $(1-\gamma)$-Lipschitz for some $\gamma\in(0,1]$, and $x^\star$ is the unique fixed point of $F$. Let $P$ be an expected $\eps$-fixed point of $F$, and let $I\equiv I^P$ be the box defined in~\eqref{eq:box}. Then either $x^\star[j]\in I[j]$ for some $j\in[d]$, or $\E_{X\sim P}\norm{X-x^\star}\le\eps/\gamma$.
\end{lemma}
\begin{proof}
    Suppose $x^\star[j]\notin I[j]$ for every $j\in[d]$. Then the sign vector $s\deq\sgn(x^\star-x)\in\{\pm1\}^d$ is the same for all $x\in\supp P$, and $s^\top(x^\star-x)=\norm{x^\star-x}$. Since $F(x^\star)=x^\star$, every $x\in\supp P$ satisfies
\begin{equation*}
  s^\top(F(x)-x)=\norm{x^\star-x}+s^\top\bigl(F(x)-F(x^\star)\bigr)
  \geq \norm{x^\star-x}-\norm{F(x)-F(x^\star)}\ge\gamma\,\norm{x-x^\star}\,.
\end{equation*}
Taking the expectation over $X\sim P$: $\gamma\,\E\norm{X-x^\star}\le s^\top\E[F(X)-X]\le\norm{\E[F(X)-X]}\le\eps$.
\end{proof}

In view of this lemma, we can invoke \cref{alg:homotopy} to efficiently compute a concentrated expected fixed point for some moderate value of $W$, and from this we can either find an approximate fixed point, or obtain $d$ intervals $I[1],\ldots,I[d]$ of total length at most $W$, at least one of which contains the corresponding coordinate of $x^\star$ (though we do not know \emph{which} one). 

\paragraph{Continuous exponential weights.} Given the above observations, we will run the continuous exponential weights algorithm for each coordinate $j\in[d]$, where each point $z_j\in[0,1]$ is viewed as an expert. The algorithm will maintain a weight function $w_j^t:[0,1]\to \R_+$ for each coordinate $j\in[d]$ and, ideally, we would like to reward each expert $z_j\in[0,1]$ by how close it  is to $x^\star[j]$. We would like that $w_j^t(z_j)$ is a belief of ``how likely it is that $z_j$ is close to $x^\star[j]$'' and we want this belief to become more accurate as $t$ increases. However, we do not know $x^\star[j]$ so we cannot properly reward our experts. \cref{alg:outer-meta} presents the scaffold of our algorithm, and we discuss below what a good choice for the subroutine \textsc{Locate} might be. 

\begin{algorithm}[ht]
\caption{\textsc{ExponentialWeightsTemplate}}\label{alg:outer-meta}
\begin{algorithmic}[1]
\Require $(1-\gamma)$-Lipschitz map $F:\X\to\X$, tolerance $\eps\in(0,1]$
\State $w_j^1(z_j)\gets1$ for all $j\in[d]$ and $z_j\in[0,1]$ \Comment{uniform prior}
\For{$t=1,2,\ldots$}
  \State Compute a box $I^t\gets\textsc{Locate}(F,w^t)$
  \For{$j\in[d]$}
    \State $r_j^t(z_j)\gets\indicator\{z_j\in I^t[j]\}$ for $z_j\in[0,1]$ \Comment{reward}
    \State $w_j^{t+1}(z_j)\propto e^{r_j^t(z_j)}\,w_j^t(z_j)$ for $z_j\in[0,1]$ \Comment{exponential weights update}
  \EndFor
\EndFor
\end{algorithmic}
\end{algorithm}

The way we reward our experts depends on the box $I^t$ returned by {\sc Locate} at every step. Intuitively, to improve our information about the exact fixed point $x^\star$, we would like that the output of \textsc{Locate} at step $t$ is a box $I^t$ that contains the fixed point and is ``small'' with respect to the densities $w^t$. To make this intuition more precise, we note that, by the guarantee of exponential weights~\citep{AHK12}, we have 
\begin{equation}\label{eq:regret}
  \sum_{t=1}^{T} \sum_{j=1}^d \E_{z_j\sim\mathrm{Unif}(C^\star[j])}\,r_j^t(z_j)\leq d\log(1/\rho)+2\sum_{t=1}^{T}\sum_{j=1}^d \E_{z_j\sim w_j^t}\,r_j^t(z_j)\,,
\end{equation}
where $C^\star$ is the neighborhood of $x^\star$ defined by
\begin{equation}
    C^\star\deq C^\star[1]\times \cdots \times C^\star[d]\,, \qquad C^\star[j]\deq[x^\star[j]-\rho,x^\star[j]+\rho]\cap[0,1]\,,
\end{equation}
for a sufficiently small $\rho>0$. 
The two sides of~\eqref{eq:regret} motivate the following two properties that we would like the output of subroutine $\textsc{Locate}(F,w^t)$ to have:
\begin{itemize}
  \item \emph{Some neighborhood $C^\star[j]$ is fully rewarded}: In every round, there exists a coordinate $j$ such that $C^\star[j]\subseteq I^t[j]$, so that
  \begin{align}
    \sum_{j=1}^d \E_{z_j\sim\mathrm{Unif}(C^\star[j])}\,r_j^t(z_j)
    \geq \sum_{j=1}^d \indicator\{C^\star[j]\subseteq I^t[j]\}\geq 1\,. ~~~~(*)
  \end{align}
  \item \emph{Only a small part of the current weights $w^t$ is rewarded}: 
  \begin{align}
    \sum_{j=1}^d \E_{z_j\sim w_j^t}\,r_j^t(z_j)=\sum_{j=1}^d w_j^t(I^t[j])\leq \frac{1}{4}\,. ~~~~(**)
  \end{align}
\end{itemize}
Intuitively, at every step, the box produced by our subroutine allows us to upweight the neighborhood of the fixed point $x^\star$ in at least one coordinate, without downweighting the neighborhoods in the other coordinates too much.
By~\eqref{eq:regret}, within a total of $T=O(d\log(1/\rho))$ rounds, there must be a round $t$ in which the subroutine $\textsc{Locate}(F,w^t)$ fails to produce a box $I^t$ satisfying both conditions.

In \cref{sec:weighted}, we present \cref{alg:weighted}, which either produces a box $I^t$ satisfying~(*) and (**), or directly returns an approximate fixed point. Therefore, in the above framework, we can force \cref{alg:weighted} to return an approximate fixed point within $T=O(d\log(1/\rho))$ rounds. Details are presented in \cref{sec:outer}.

\subsection{Roadmap} 
\Cref{sec:unweighted} provides an efficient algorithm for computing concentrated expected fixed points (\cref{alg:homotopy}), and \cref{sec:weighted} extends this algorithm to output  expected fixed points that are concentrated with respect to a  weighted width (\cref{alg:weighted}). \Cref{sec:outer} uses \cref{alg:weighted} as the subroutine $\textsc{Locate}$ of \cref{alg:outer-meta} and proves \cref{thm:main}.

\section{Concentrated Expected Fixed Point Computation}\label{sec:inner}

In this section, we show how to efficiently compute a concentrated expected fixed point (\cref{sec:unweighted}), and how to make its box small with respect to given weights (\cref{sec:weighted}). Throughout this section, $G:\R^d\to\X$ is non-expansive.

\subsection{Computing a concentrated expected fixed point}\label{sec:unweighted}

To compute an expected fixed point that is concentrated, we consider the homotopy $G_k(x)\deq \lambda_k\,G(x)$ with an appropriately chosen sequence $0=\lambda_0<\lambda_1<\cdots<\lambda_K\leq 1$, so that we may start from the (trivially concentrated) expected fixed point $P_0=\dirac_0$ of $G_0$, progressively compute an expected fixed point $P_k$ of each $G_k$ while ensuring that $P_k$ is concentrated (up to some small probability mass that $P_k$ puts outside a small-width box), and finally return $P_K$ at step $K$, which is an expected $\eps$-fixed point of $G$ as long as $1-\lambda_K\leq \frac{\eps}{d}$.

Two observations guide our construction:
\begin{itemize}
  \item Suppose that $d(\lambda_{k+1}-\lambda_k)\leq h(1-\lambda_{k+1})$ for some $h>0$. Then, starting from an expected fixed point $P_k$ of $G_k$, we can formulate a linear program (LP) to compute an expected fixed point of $G_{k+1}$. We argue that this linear program is feasible, and that it has a solution $P_{k+1}$ that takes the form $\mathrm{Law}(X_k+hE_k)$, where $X_k$ and $E_k$ are independent, sampled from $P_k$ and $\pi_k$ respectively, where $\pi_k$ is an appropriately chosen distribution over the coordinate vectors $\pm e_1,\ldots,\pm e_d$. We may choose our parameters in the following way
\begin{equation}\label{eq:schedule-overview}
  \lambda_k\deq1-\Bigl(1-\frac h{2d}\Bigr)^k\,,\qquad K\asymp \frac{d\log(d/\eps)}{h}\,,
\end{equation} 
so that our preconditions hold and our homotopy computes an expected fixed point $P_K$ of $G_K$ and thus an expected $\eps$-fixed point of $G$.
\item With $P_k$'s chosen in this way, each $h^{-1}X_k$ is a sum of $k$ independent random coordinate vectors and therefore $X\sim P_k$ satisfies $\norm{X-\E_{P_k}[X]}=\widetilde{O}(h\sqrt{dK})=\widetilde{O}(d\sqrt{h})$ with \emph{high probability}. This yields a small-width box that $P_k$ puts most of its mass on. The width bound of this box becomes a constant if $h=\widetilde \Theta(1/d^2)$. 
\end{itemize}
The challenge with the construction above is that the support size might be multiplied by a factor of $2d$ at every round, so $\supp P_K$ can become exponentially large. To avoid this exponential blowup, we instead construct $P_{k+1}$ from $P_k$ based on the following two criteria: (1) $P_{k+1}$ is an expected fixed point of $G_{k+1}$ with small support, and (2) $P_{k+1}$ has a concentration property similar to that of the naive construction $\mathrm{Law}(X_k+hE_k)$. We ensure (1) by picking a basic feasible solution of the LP, and ensure (2) by optimizing a linear objective that controls the concentration of $P_{k+1}$.

\paragraph{The algorithm.} We now pin down the details of the above outline. Consider the homotopy $G_k(x)\deq \lambda_k\,G(x)$ with the choice of parameters $0=\lambda_0<\lambda_1<\cdots<\lambda_K\leq 1$ above. We will commit to the constant factor in the definition of $K$ and the precise choice of \(h\asymp d^{-2}\log^{-2}(d/\eps)\) later. Note that the map $G_k$ is $\lambda_k$-Lipschitz, since $G$ is non-expansive. 
Our algorithm computes an expected fixed point $P_k$ of $G_k$ for $k=0,1,\ldots,K$, starting from $P_0=\dirac_0$, while guaranteeing that every such distribution is ``nearly concentrated,'' i.e.~places most of its mass in a small-width box. 

\begin{algorithm}[ht]
\caption{\textsc{Homotopy}}\label{alg:homotopy}
\begin{algorithmic}[1]
\Require Non-expansive map $G:\R^d\to\X$, target error $\eps\in(0,1]$ and width $W>0$.
\State Set the step size $h>0$, schedule $0=\lambda_0<\lambda_1<\cdots<\lambda_K<1$, parameters $\zeta, \eta>0$ as in~\eqref{eq:steps}, \eqref{eq:schedule} and~\eqref{eq:zeta}
\State Initialize $P_0\gets\dirac_0$
\For{$k=0,1,\ldots,K-1$}
    \State $S_{k}^*\gets \supp P_k$
  \State $S_{k}\gets S_k^*+\{\pm he_1,\ldots,\pm he_d\}$ and feasible set
\begin{equation}\label{eq:polytope}
  \cQ_k\deq\bigl\{Q\in\Delta(S_k):\E_{X\sim Q}[G_{k+1}(X)-X]=0\bigr\}\,.
\end{equation}
  \State $P_{k+1}\gets$ a basic optimal solution of the LP 
  \label{line:lp}
\begin{equation}
  \min_{Q\in\cQ_k} L_{k}(Q)\deq -2d+\sum_{j=1}^d\sum_{\sigma\in\{-1,1\}}\frac{\E_{X\sim Q}\exp(\sigma\eta X[j])}{\E_{X\sim P_k}\exp(\sigma\eta X[j])}\,.
\end{equation}
\EndFor
\State $P\gets$ the law $P_K$ conditioned on $\{x\in \supp P_K:P_K(x)\ge\zeta\}$\label{line:truncate}
\State $I[j]\gets [\min_{x\in\supp P}x[j], \max_{x\in\supp P}x[j]]$ for every $j\in[d]$
\State \Return $P$ and $I=I[1]\times \ldots \times I[d]$
\end{algorithmic}
\end{algorithm}

Importantly, if $P_k$ is an expected fixed point of $G_k$, then it is an expected $\eps_k$-fixed point of $G_{k+1}$ with $\eps_k\deq d(\lambda_{k+1}-\lambda_k)$; i.e., $P_k$ serves as a ``warm start'' for the expected fixed point problem of $G_{k+1}$.
To pass from $G_k$ to $G_{k+1}$, the algorithm first computes a candidate support $S_k$ for the expected fixed point of $G_{k+1}$, derived from the support $S_k^*=\supp P_k$ as follows:
\begin{equation}\label{eq:enlarge}
  S_{k}\deq \{x\pm he_j:x\in S_k^*,\ j\in[d]\}\,.
\end{equation}
Note that $S_{k}$ has at most $2d\lvert S_k^*\rvert$ points. The expected fixed points of $G_{k+1}$ supported on $S_{k}$ form a polytope $\cQ_{k}\subseteq \Delta(S_{k})$ defined by $d+1$ linear equations and non-negativity constraints:
\begin{equation}\label{eq:cQ_k}
  \cQ_k\deq\bigl\{Q\in\Delta(S_k):\E_{X\sim Q}[G_{k+1}(X)-X]=0\bigr\}\,.
\end{equation}
We first argue that this set is nonempty in the following lemma. Then our algorithm computes an exact expected fixed point $P_{k+1}$ of $G_{k+1}$ supported on at most $d+1$ points of $S_{k}$ by solving an LP.

\begin{lemma}[Feasibility]\label{lem:feasible}
Let $h>0$ and $0\le k<K$ satisfy $d\,(\lambda_{k+1}-\lambda_k)\le h\,(1-\lambda_{k+1})$, and let $P_k$ be an expected fixed point of $G_k$ with support $S_k^*$. Suppose also $S_k=(S_{k}^*+h\D)$ as in \eqref{eq:enlarge} with $\D=\{\pm e_1,\ldots,\pm e_d\}$, and let $\cQ_k$ be as in~\eqref{eq:cQ_k}.

Then there is $\pi_k\in\Delta(\D)$ such that the law $Q_k$ of $X+hE$, for independent $X\sim P_k$ and $E\sim\pi_k$, belongs to $\cQ_k$. 
\end{lemma}

\begin{proof}
For any vector $e\in\R^d$, let $r(e)\deq\E_{X\sim P_k}[G_{k+1}(X+he)-(X+he)]$. For $\pi\in\Delta(\D)$, the law $Q$ of $X+hE$ is supported on $S_k$ and satisfies $\E_{Y\sim Q}[G_{k+1}(Y)-Y]=\sum_{e\in\D}\pi_e\,r(e)$.

It suffices to prove that the following LP is feasible:
\begin{equation}\label{eq:pi-lp}
  \pi\in\Delta(\D):\qquad \sum_{e\in\D} \pi_e\, r(e)=0\,.
\end{equation}
To this end, by the separating hyperplane theorem, $0$ lies in the convex hull of $\{r(e):e\in\D\}$ if and only if $\max_{e\in\D}u^\top r(e)\ge0$ for every $u\in\R^d$. 

We will indeed show that, for every $u\in\R^d$, we have $u^\top r(e)\ge0$ for any $e\in\D$ satisfying $u^\top e=-\norm[\infty]{u}$. To see this, decompose $r(e)=r(0)-he+\xi(e)$, where $\xi(e)\deq\E_{X\sim P_k}[G_{k+1}(X+he)-G_{k+1}(X)]$ satisfies $\norm{\xi(e)}\le \lambda_{k+1}h\norm{e}$ since $G_{k+1}$ is $\lambda_{k+1}$-Lipschitz. Then
\begin{equation*}
  u^\top r(e)=u^\top r(0)+h\,\norm[\infty]{u}+u^\top\xi(e)\ge\bigl(h-\lambda_{k+1}h-\norm{r(0)}\bigr)\norm[\infty]{u}\ge0\,,
\end{equation*}
where the last inequality holds because $\E_{X\sim P_k}[G_k(X)-X]=0$ and thus $r(0)=\E_{X\sim P_k}[G_{k+1}(X)-X]=(\lambda_{k+1}-\lambda_k)\,\E_{X\sim P_k}G(X)$ satisfies $\norm{r(0)}\le d\,(\lambda_{k+1}-\lambda_k)\le h\,(1-\lambda_{k+1})$. 
\end{proof}

\paragraph{Enforcing low width.} Note that $\cQ_k$ is defined by nonnegativity constraints along with $d+1$ linear equations (including the normalization constraint). Thus each vertex of $\cQ_{k}$ is supported on at most $d+1$ points from the set $S_k$. Our goal is to choose a vertex $P_{k+1}\in \cQ_k$ such that $P_{k+1}$ is also nearly concentrated, i.e.~places most of its mass in a small-width box. To this end, we aim to choose a distribution $Q\in\cQ_{k}$ with a small potential $\Phi(Q)$, defined as follows: 
\begin{equation}\label{eq:potential}
  \Phi(Q)\deq\sum_{j=1}^d\sum_{\sigma\in\{-1,1\}}\log\E_{X\sim Q}\exp(\sigma\cdot \eta X[j])\,,
\end{equation}
where $\eta>0$ is a parameter that will be chosen later in~\eqref{eq:zeta}, and will work out to be $\eta\asymp  d\log\frac d\eps$. This quantity is a measure of the average concentration of coordinates about their mean.

This potential is concave in $Q$ and therefore hard to minimize. Instead, we consider the following surrogate loss:
\begin{equation}\label{eq:linear-objective}
  L_{k}(Q)\deq -2d+\sum_{j=1}^d\sum_{\sigma\in\{-1,1\}}\frac{\E_{X\sim Q}\exp(\sigma\eta X[j])}{\E_{X\sim P_k}\exp(\sigma\eta X[j])}\,.
\end{equation}
Since $\log y\le y-1$, we have
\begin{equation}\label{eq:linearization}
  \Phi(Q)-\Phi(P_k)=\sum_{j,\sigma}\log\frac{\E_{X\sim Q}\exp(\sigma\eta X[j])}{\E_{X\sim P_k}\exp(\sigma\eta X[j])}\le L_k(Q)\,, \qquad \forall Q\in\cQ_k\,.
\end{equation}
The resulting problem $\min_{Q\in\cQ_k}L_k(Q)$ is an LP, and its basic optimal solutions are vertices of $\cQ_k$. 

Now, \cref{lem:feasible} guarantees that there is a feasible distribution $Q_k\in \cQ_k$ of the form ${\rm Law}(X+hE)$ for independent $X\sim P_k$ and $E\sim\pi_k$, where $\pi_k\in\Delta(\D)$ is given by the lemma. For this distribution, as long as $\eta h\leq 1$,
\begin{equation}\label{eq:shift-objective}
\begin{aligned}
  L_k(Q_k)&=-2d+\sum_{j,\sigma} \frac{\E_{X\sim P_k, E\sim \pi_k}\exp(\sigma\eta (X[j]+hE[j]))}{\E_{X\sim P_k}\exp(\sigma\eta X[j])} \\
  &=-2d+\sum_{j,\sigma} \brk*{ 1+\pi_k(+e_j)[\exp(\sigma\eta h)-1] +\pi_k(-e_j) [\exp(-\sigma\eta h)-1] } \\
  &=e^{\eta h}+e^{-\eta h}-2\leq 2(\eta h)^2\,,
\end{aligned}
\end{equation}
where the second equality uses the independence of $X$ and $E$, the third uses $\sum_j(\pi_k(+e_j)+\pi_k(-e_j))=1$, and the inequality uses $e^y+e^{-y}-2\le2y^2$ for $\lvert y\rvert\le1$. 

As $P_{k+1}$ is chosen to be a basic optimal solution of $\min_{Q\in\cQ_k} L_k(Q)$, it is a vertex of $\cQ_k$, so it is supported on at most $d+1$ points, and $L_k(P_{k+1})\leq L_k(Q_k)\leq 2(\eta h)^2$. Therefore, by~\eqref{eq:linearization}, $\Phi(P_{k+1})-\Phi(P_k)\leq 2(\eta h)^2$.

\paragraph{Truncation.} At step $K$, telescoping gives $\Phi(P_K)\leq \Phi(P_0)+2K(\eta h)^2=2K(\eta h)^2$. This allows us to argue that $X\sim P_K$ must belong to a small box with \emph{high probability}. Therefore, to produce a distribution with low width, we can simply truncate $P_K$ to $P$ as in Line~\ref{line:truncate} of \cref{alg:homotopy}, for some $\zeta \asymp\frac{\eps}{d^2\log(d/\eps)}$ to be made precise later. This choice of $\zeta$ guarantees that the set $\{x\in \supp P_K:P_K(x)\ge\zeta\}$ is non-empty because $P_K$ is supported on at most $d+1$ points. Thus, $P$ is well-defined and the following are also well-defined
\begin{equation}
  x_-[j]\deq\min_{x\in\supp P}x[j]\,, \qquad x_+[j]\deq\max_{x\in\supp P}x[j]\,.
\end{equation}
Since $\supp P$ is non-empty and every point in $\supp P$ has $P_K$-probability at least $\zeta$, we have
\begin{equation*}
  2K(\eta h)^2\ge\Phi(P_K)\ge \sum_{j=1}^d \brk*{\log\bigl(\zeta\,e^{\eta x_+[j]}\bigr)+\log\bigl(\zeta\,e^{-\eta x_-[j]}\bigr)}=\eta\sum_{j=1}^d \,(x_+[j]-x_-[j])-2d\log\frac1\zeta\,.
\end{equation*}
Rearranging gives
\begin{equation}\label{eq:up-width}
  \width(P)=\sum_{j=1}^d \,(x_+[j]-x_-[j])\leq \frac{2d\log(1/\zeta)}{\eta}+2K\eta h^2\,,
\end{equation}
and, with our choice of parameters below, the right hand side will work out to be any desired $W$.
Moreover, the truncation step throws away at most $(d+1)\zeta$ probability mass from $P_K$. Thus, to keep the discarded mass small and to minimize the right-hand side of~\eqref{eq:up-width}, we choose
\begin{equation}\label{eq:zeta}
  \zeta\deq\frac{\eps}{4(d+1)(d+Kh)}\,,\qquad\eta\deq\frac1h\sqrt{\frac{d\log(1/\zeta)}{K}}\,,
\end{equation}
where $\eps\in(0,1]$ is the target accuracy. With this choice, $\eta h\le1$ holds as long as $K\ge d\log(1/\zeta)$. Finally, to ensure the condition $d\,(\lambda_{k+1}-\lambda_k)\le h\,(1-\lambda_{k+1})$ of \cref{lem:feasible}, we choose the schedule as 
\begin{equation}\label{eq:schedule}
  \lambda_k\deq1-\Bigl(1-\frac h{2d}\Bigr)^k\,.
\end{equation}
Collecting the arguments above and upper bounding the truncation error of going from $P_K$ to $P$ gives the following theorem.

\begin{theorem}[Concentrated expected fixed point]\label{thm:inner}
Let $G:\R^d\to\X$ be non-expansive, and let $\eps, W\in(0,1]$. Suppose that the step size $h>0$ and the number of rounds $K$ are chosen as 
\begin{equation}\label{eq:steps}
   h\deq\frac{W^2}{256\,d^2\Lambda^2}\,\qquad~~\text{and}~~\qquad K\deq\Bigl\lceil\frac{2d\Lambda}h\Bigr\rceil\,,\qquad\text{where}~~~\Lambda\deq\Bigl\lceil\log\frac{2d}\eps\Bigr\rceil\,,
\end{equation}
the probability cutoff $\zeta$ and inverse temperature parameter $\eta$ of the objective function are chosen as in~\eqref{eq:zeta} and the homotopy schedule $\lambda_k$ is chosen as in~\eqref{eq:schedule}.
Then \cref{alg:homotopy} returns a distribution $P$ supported on at most $d+1$ points, together with its box $I$, such that $P$ is an expected $\eps$-fixed point of $G$ and
\begin{equation}\label{eq:width}
  \width(P)=\sum_{j=1}^d \lvert I[j]\rvert \le W\,.
\end{equation}
It solves $K$ linear programs, each with at most $2d(d+1)$ variables and $d+1$ equality constraints, and evaluates $G$ at most $2d(d+1)K=O\left(d^5\left(\log\frac{2d}\eps\right)^3W^{-2}\right)$ times.
\end{theorem}

\begin{proof}[Proof of \cref{thm:inner}]
By definition, $h\leq 1$, and $\lambda_{k+1}-\lambda_k=\frac h{2d}\,(1-\lambda_k)$ and $1-\lambda_{k+1}=\bigl(1-\frac h{2d}\bigr)(1-\lambda_k)\ge\frac12\,(1-\lambda_k)$, so $d\,(\lambda_{k+1}-\lambda_k)=\frac h2\,(1-\lambda_k)\le h\,(1-\lambda_{k+1})$ as needed by Lemma~\ref{lem:feasible}. It is also straightforward to verify that $\log(1/\zeta)\leq 4\Lambda$ and $K\geq d\log(1/\zeta)$, so $\eta h\leq 1$. By~\eqref{eq:up-width} and~\eqref{eq:zeta}, and since $Kh\le2d\Lambda+h\le3d\Lambda$,
\begin{equation*}
  \width(P)\le4h\sqrt{Kd\log(1/\zeta)}\le4\sqrt h\,\sqrt{3d\Lambda\cdot4d\Lambda}=4\sqrt{12}\,d\Lambda\sqrt h=\frac{\sqrt{12}}4\,W\le W\,.
\end{equation*}

The probability mass $\mu$ that we truncated from $P_K$ is bounded by $\mu\le(d+1)\zeta=\eps/(4(d+Kh))\le1/4$, every $x\in S_K^*$ satisfies $\norm{\lambda_KG(x)-x}\le d+Kh$, and $\E_{X\sim P_K}[\lambda_KG(X)-X]=0$. Hence
\begin{equation*}
  \norm{\E_{X\sim P}[\lambda_KG(X)-X]}=\frac1{1-\mu}\,\Bigl\lVert\sum_{x:P_K(x)<\zeta}P_K(x)\,(\lambda_KG(x)-x)\Bigr\rVert_1\le\frac\mu{1-\mu}\,(d+Kh)\le\frac\eps3\,.
\end{equation*}
Moreover, $1-\lambda_K=(1-h/(2d))^K\le e^{-Kh/(2d)}\le e^{-\Lambda}\le\eps/(2d)$, and $\norm{G(x)}\le d$. Therefore,
\begin{equation*}
  \norm{\E_{X\sim P}[G(X)-X]}\le\norm{\E_{X\sim P}[\lambda_KG(X)-X]}+(1-\lambda_K)\,d\le\frac\eps3+\frac\eps2\le\eps\,.
\end{equation*}
\end{proof}

\subsection{Extension: controlling weighted width}\label{sec:weighted}

\Cref{alg:homotopy} controls the total length $\sum_j\lvert I^P[j]\rvert$ of the box containing the support of the output expected $\eps$-fixed point $P$. In this subsection, we make the box small with respect to coordinate-wise weight measures. Specifically, let $w=(w_1,\ldots,w_d)$, where each $w_j$ is a probability density on $[0,1]$, and write $w_j([a,b])\deq\int_a^b w_j$ for an interval $[a,b]\subseteq[0,1]$. For a finitely supported distribution $P$ over $\X$ with box $I^P$ as in~\eqref{eq:box}, we define its \emph{weighted width} as
\begin{equation}\label{eq:weighted-width}
  \width_w(P)\deq\sum_{j=1}^dw_j(I^P[j])\,.
\end{equation}
If every $w_j$ is uniform, then $\width_w(P)=\width(P)$. 

\Cref{sec:ew-overview} explains how we will make use of the notion of weighted width. Roughly speaking, we will progressively update the weights so that they (eventually) concentrate around the fixed point of the target map. Thus, when a concentrated expected fixed point $P$ satisfies $x^\star[j]\in I^P[j]$, a bounded weighted width $\width_w(P)$ forces $I^P[j]$ to be short, which allows us to locate $x^\star[j]$ more precisely.

In the remainder of this section, we describe how to compute expected fixed points that are concentrated with respect to weighted width, by appealing to \cref{alg:homotopy}. In particular, given a map $F$ of interest, we will apply \cref{alg:homotopy} to a map $G$ derived from $F$ by the following coordinate-wise change of variables:

\begin{itemize}
\item \emph{Change of variables:} For every $j\in[d]$, let $D_j$ be the cumulative distribution function of $w_j$, i.e., 
\begin{equation}\label{eq:weighted-rank}
  D_j(x_j)\deq\int_0^{x_j}w_j(z)\,\mathrm dz\,,\qquad \psi_j(x_j)\deq\frac12\,x_j+\frac12\,D_j(x_j)\,,\qquad x_j\in[0,1]\,,
\end{equation}
so that $\psi_j$ is the cumulative distribution function of the mixture $\frac12\,\mathrm{Unif}[0,1]+\frac12\,w_j$. We write $\psi(x)\deq(\psi_j(x[j]))_{j\in[d]}$ for $x\in\X$. Let $\phi_j\deq\psi_j^{-1}:[0,1]\to[0,1]$ and $\phi(x)\deq(\phi_1(x[1]),\ldots,\phi_d(x[d]))$ for $x\in\X$. 

\item \emph{Modified map:} Given a non-expansive map $F:\X\to\X$, we construct
\begin{equation}\label{eq:weighted-map}
  G(x)\deq x+\frac12\,\bigl(F(\phi(x))-\phi(x)\bigr)\,.
\end{equation}
\end{itemize}
As usual, we extend both $\phi$ and $G$ to $\R^d$ by $\phi(x)\deq\phi(\clip x)$ and $G(x)\deq G(\clip x)$. Note that $\phi$ maps fixed points of $G$ to fixed points of $F$, and that $G$ is non-expansive by the following lemma.
\begin{lemma}\label{lem:Gtil}
Suppose that $F$ is non-expansive. Then $G$ is non-expansive.
\end{lemma}
\begin{proof}
Note that $\psi_j:[0,1]\to[0,1]$ is a strictly increasing bijection for every $j\in[d]$. Therefore, we only need to prove that
\begin{equation*}
  \norm{G(\psi(x))-G(\psi(y))}\leq \norm{\psi(x)-\psi(y)}\,, \qquad\forall x,y\in\X\,.
\end{equation*}
This is straightforward, as $G(\psi(x))=\frac12\,\bigl(D(x)+F(x)\bigr)$, where we write $D(x)\deq(D_j(x[j]))_{j\in[d]}$, and
\begin{equation*}
  \norm{\psi(x)-\psi(y)}=\frac12\norm{x-y}+\frac12\norm{D(x)-D(y)}\,,
\end{equation*}
since every $D_j$ is nondecreasing. Hence, since $F$ is non-expansive,
\begin{equation*}
  \norm{G(\psi(x))-G(\psi(y))}\le\frac12\norm{F(x)-F(y)}+\frac12\norm{D(x)-D(y)}\le\norm{\psi(x)-\psi(y)}\,.\qedhere
\end{equation*}
\end{proof}

\begin{algorithm}[ht]
\caption{\textsc{WeightedHomotopy}}\label{alg:weighted}
\begin{algorithmic}[1]
\Require Non-expansive map $F:\X\to\X$, probability densities $w=(w_1,\ldots,w_d)$ on $[0,1]$, target error $\eps_0\in(0,1]$ and width $W>0$.
\State Define $\phi$ and $G$ by~\eqref{eq:weighted-rank} and~\eqref{eq:weighted-map}
\State $(\Ptil,\Itil)\gets\textsc{Homotopy}(G,\eps_0,W)$ \Comment{run \cref{alg:homotopy}}
\State $P\gets$ the law of $\phi(\Xtil)$ for $\Xtil\sim\Ptil$, and $I\gets \phi(\Itil)$
\State \Return $P$ and $I$
\end{algorithmic}
\end{algorithm}

\begin{corollary}\label{cor:weighted}
Let $F:\X\to\X$ be $(1-\gamma)$-Lipschitz with fixed point $x^\star$, let $w=(w_1,\ldots,w_d)$ be probability densities on $[0,1]$, and let $\eps_0,W\in(0,1]$. Then \cref{alg:weighted} returns a distribution $P$ over $\X$ supported on at most $d+1$ points such that $\width_w(P)\le2W$, and at least one of the following holds:
\begin{itemize}
  \item $\E_{X\sim P}\norm{X-x^\star}\le4\eps_0/\gamma$, or
  \item $\bigl[x^\star[j]-\eps_0/d,\,x^\star[j]+\eps_0/d\bigr]\cap[0,1]\subseteq I^P[j]$ for some $j\in[d]$.
\end{itemize}
\end{corollary}

\begin{proof}
By \cref{lem:Gtil} and \cref{thm:inner}, $\Ptil$ is an expected $\eps_0$-fixed point of $G$, supported on at most $d+1$ points, with $\width(\Ptil)=\sum_j\lvert\Itil[j]\rvert\le W$. 

Since $\phi$ maps $\R^d$ to $\X$, the distribution $P$ is supported on $\X$, and its box is $I=\phi(\Itil)\subseteq\X$. We write $I[j]=[a_j,b_j]$ and $\Itil[j]=[\widetilde{a}_j,\widetilde{b}_j]$. Then, we can bound
\begin{equation}
  w_j(I[j])=\int_{a_j}^{b_j} w_j(z)\,\mathrm dz=D_j(b_j)-D_j(a_j)\leq 2(\psi_j(b_j)-\psi_j(a_j))\leq 2(\widetilde{b}_j-\widetilde{a}_j)=2 \lvert\Itil[j]\rvert\,.
\end{equation}
Summing over $j$ gives $\width_w(P)\le2\width(\Ptil)\le2W$.

It remains to prove the dichotomy. Let $\rho\deq\eps_0/d$ and $C^\star[j]\deq[x^\star[j]-\rho,x^\star[j]+\rho]\cap[0,1]$. Suppose that no $C^\star[j]$ is contained in $I[j]$; we show that $\E_{X\sim P}\norm{X-x^\star}\le4\eps_0/\gamma$. Choose $y[j]\in C^\star[j]\setminus I[j]$ for every $j$. Then $\norm{y-x^\star}\le d\rho=\eps_0$, and $s\deq\sgn(y-x)$ is the same for all $x\in\supp P$, since $\supp P\subseteq I$. For $\xtil\in\supp\Ptil$ and $x\deq\phi(\xtil)$, we have 
\begin{equation*}
  G(\xtil)-\xtil=\frac12\,\bigl(F(x)-x\bigr)+\bigl(\clip\xtil-\xtil\bigr)\,.
\end{equation*}
Moreover, $s^\top(\clip\xtil-\xtil)\ge0$: if $\xtil[j]<0$, then $x[j]=0\in I[j]$, so $y[j]>0$ and $s[j]=1$; similarly if $\xtil[j]>1$, then $x[j]=1\in I[j]$, so $y[j]<1$. 

Taking the expectation over $\Xtil\sim\Ptil$, we get $s^\top\E_{X\sim P}[F(X)-X]\le 2\,s^\top\E[G(\Xtil)-\Xtil]\le 2\eps_0$. On the other hand, as in the proof of \cref{lem:box}, using $F(x^\star)=x^\star$, every $x\in\supp P$ satisfies
\begin{align*}
  s^\top(F(x)-x)
  &=\norm{y-x}+s^\top(F(x)-F(x^\star))+s^\top(x^\star-y)\\
  &\ge \norm{y-x}-\norm{F(x)-F(x^\star)}-\norm{x^\star-y} \\
  &\ge \gamma\norm{x-x^\star}-2\norm{y-x^\star}\ge\gamma\norm{x-x^\star}-2\eps_0\,.
\end{align*}
Combining the two bounds gives $\gamma\,\E_{X\sim P}\norm{X-x^\star}\le4\eps_0$.
\end{proof}

\section{Proof of Theorem~\ref{thm:main}}\label{sec:outer}

We describe how to use \cref{alg:weighted} as a subroutine for \cref{alg:outer-meta}. Let $F:\X\to\X$ be $(1-\gamma)$-Lipschitz for a known $\gamma\in(0,1]$, let $x^\star$ be the unique fixed point of $F$, and let $\eps\in(0,1]$ be the target approximation.

As explained in \cref{sec:ew-overview}, the key idea is to maintain continuous exponential weights $w_j^t:[0,1]\to \R_+$ for each coordinate $j\in[d]$, so that (ideally) each point $z_j\in[0,1]$, viewed as an expert, gets rewarded when $z_j$ is close to $x^\star[j]$. Roughly speaking, $w_j^t(z_j)$ should correspond to ``how likely it is that $z_j$ is close to $x^\star[j]$''. 
This suggests the following procedure:
\begin{itemize}
  \item Make one call to \cref{alg:weighted} (with respect to weights $w^t$) to get a distribution $P^t$ and intervals $I^t[1],\ldots,I^t[d]$.
  \item By \cref{cor:weighted}, either $\supp P^t$ already contains an approximate fixed point (\emph{success}), or there exists a coordinate $j\in[d]$ such that $I^t[j]$ contains a neighborhood of $x^\star[j]$ (\emph{failure}).
\end{itemize}
We then update the weights as in \cref{alg:outer-meta}: we set the reward $r_j^t(z_j)\deq\indicator\{z_j\in I^t[j]\}$ and update $w_j^{t+1}(z_j)\propto_{[0,1]} e^{r_j^t(z_j)}\,w_j^t(z_j)$, starting from $w_j^1\equiv1$. 

We specify the algorithm in \cref{alg:outer}. By the argument in \cref{sec:ew-overview}, we have the following guarantee.

\begin{algorithm}[ht]
\caption{\textsc{ExponentialWeights}}\label{alg:outer}
\begin{algorithmic}[1]
\Require $(1-\gamma)$-Lipschitz map $F:\X\to\X$, tolerance $\eps\in(0,1]$
\State $w_j^1(z_j)\gets1$ for all $j\in[d]$ and $z_j\in[0,1]$ \Comment{uniform prior}
\For{$t=1,2,\ldots$}
  \State $(P^t,I^t)\gets\textsc{WeightedHomotopy}(F,w^t,\eps_0=\gamma\eps/8,W=1/8)$ \Comment{\cref{alg:weighted}}
  \If{$\norm{F(x)-x}\le\eps$ for some $x\in\supp P^t$}
    \State \Return $x$
  \EndIf
  \For{$j\in[d]$}
    \State $r_j^t(z_j)\gets\indicator\{z_j\in I^t[j]\}$ for $z_j\in[0,1]$ \Comment{reward}
    \State $w_j^{t+1}(z_j)\propto e^{r_j^t(z_j)}\,w_j^t(z_j)$ for $z_j\in[0,1]$ \Comment{exponential weights}\label{line:ew}
  \EndFor
\EndFor
\end{algorithmic}
\end{algorithm}

\begin{proposition}\label{prop:outer}
\Cref{alg:outer} returns a point $x$ with $\norm{F(x)-x}\le\eps$ within $2d\log(8d/(\gamma\eps))+1$ rounds. It evaluates $F$ at $\poly(d,\log(1/\gamma),\log(1/\eps))$ points, solves $\poly(d,\log(1/\gamma),\log(1/\eps))$ linear programs with $O(d^2)$ variables and constraints, and performs $\poly(d,\log(1/\gamma),\log(1/\eps))$ other arithmetic operations.
\end{proposition}
\begin{proof}
Let $\rho\deq\gamma\eps/(8d)$ and $C^\star[j]\deq[x^\star[j]-\rho,x^\star[j]+\rho]\cap[0,1]$ for $j\in[d]$. In every round $t$, the weights $w^t=(w_1^t,\ldots,w_d^t)$ are probability densities, and \cref{cor:weighted} with $w=w^t$, $\eps_0=\gamma\eps/8$ and $W=1/8$ gives
\begin{equation}\label{eq:cheap-bets}
  \sum_{j=1}^dw_j^t(I^t[j])=\width_{w^t}(P^t)\le\frac14\,.
\end{equation}

It remains to bound the number of rounds.
For completeness, we repeat the standard argument for exponential weights. Consider the potential $\Psi^t\deq\prod_jw_j^t(C^\star[j])$. Since $w_j^1$ is uniform, we have $\Psi^1\ge\rho^d$, and always $\Psi^t\le1$. In round $t$, the update of Line~\ref{line:ew} is formally 
\begin{equation}
  w_j^{t+1}(z_j)=\frac{e^{r_j^t(z_j)}\,w_j^t(z_j)}{\int_0^1e^{r_j^t}w_j^t}=\frac{e^{r_j^t(z_j)}\,w_j^t(z_j)}{1+(e-1)\,w_j^t(I^t[j])}\,,\qquad z_j\in[0,1]\,.
\end{equation}
Hence, on a failed round $t$, i.e., one in which \cref{alg:outer} does not return, every $x\in\supp P^t$ satisfies $\norm{F(x)-x}>\eps$, and hence $\norm{x-x^\star}>\eps/2=4\eps_0/\gamma$, since $\norm{F(x)-x}\le2\norm{x-x^\star}$. Thus $\E_{X\sim P^t}\norm{X-x^\star}>4\eps_0/\gamma$, and \cref{cor:weighted} implies that $C^\star[j]\subseteq I^t[j]$ for some $j$, since $\rho=\eps_0/d$. Then 
\begin{equation}
  w_j^{t+1}(C^\star[j])\geq \frac{w_j^t(C^\star[j])}{1+(e-1)\,w_j^t(I^t[j])}\,, 
\end{equation}
and when $C^\star[j]\subseteq I^t[j]$,
\begin{equation}
  w_j^{t+1}(C^\star[j])\geq \frac{e\,w_j^t(C^\star[j])}{1+(e-1)\,w_j^t(I^t[j])}\,.
\end{equation}
By $\log(1+y)\le y$ and~\eqref{eq:cheap-bets},
\begin{equation*}
  \log\frac{\Psi^{t+1}}{\Psi^t}\ge1-\sum_{j=1}^d\log\bigl(1+(e-1)\,w_j^t(I^t[j])\bigr)\ge1-\frac{e-1}4\,.
\end{equation*}
So the number $T$ of failed rounds satisfies $T(1-(e-1)/4)\le\log(1/\rho^d)=d\log(1/\rho)$. This gives the claimed bound on the number of rounds.

Finally, we analyze the complexity of \cref{alg:outer}. There are $T+1$ calls to \cref{alg:homotopy}, each of which requires solving $K=O(d^3\log^3(d/(\gamma\eps)))$ linear programs (each with at most $2d(d+1)$ variables and $d+1$ equality constraints) and evaluating $F$ at most $2d(d+1)K$ times. The remaining work in each step of \cref{alg:homotopy} and \cref{alg:weighted} takes $\poly(d)$ arithmetic operations. In particular, $w_j^t$ is piecewise constant with at most $2t-1$ pieces, so $\psi_j$ and $\phi_j$ can be evaluated with $O(t)$ arithmetic operations. The polynomial complexity therefore follows immediately.
\end{proof}

\begin{proof}[Proof of \cref{thm:main}]
For the given $\ell_1$-non-expansive map $F$ and $\varepsilon\in(0,1]$, let $\gamma\deq\varepsilon/(4d)$ and $\Ftil\deq(1-\gamma)F$. Then $\Ftil:\X\to\X$ is $(1-\gamma)$-Lipschitz, and $\gamma\le1/2$. By \cref{prop:outer} applied to $\Ftil$ with tolerance $\varepsilon/2$, \cref{alg:outer} returns $x$ with $\norm{\Ftil(x)-x}\le\varepsilon/2$, using the claimed numbers of evaluations, linear programs and arithmetic operations. Then
\begin{equation*}
  \norm{F(x)-x}\le\norm{\Ftil(x)-x}+\gamma\,\norm{F(x)}\le\frac\varepsilon2+\gamma d\le\varepsilon\,.\qedhere
\end{equation*}
\end{proof}

\bibliographystyle{alphanat}
\bibliography{main}

\end{document}